# Giant anomalous Hall effect and topological Hall effect above Room-temperature in the quasi-kagome Weyl ferromagnet $Fe_2Ge$

Peixin Ma[1,2,#], Liangliang Huang[1,2,#], Yong Zhang[1,3], Qi-Xun Wen[1,2], Yonglong Xue[1,3], Minghui Gao[1,2], Haipeng Zhu[1,2], Yujie Qiu[1,3], Feng Tang[1,2*], Jian Zhou[1,3], Shu-Hua Yao[1,3], Yang-Yang Lv[1,3*], Y. B. Chen[1,2], Yan-Feng Chen[1,3,4]

[1] National Laboratory of Solid State Microstructures, Nanjing University, Nanjing 210093, China

[2] Department of Physics, Nanjing University, Nanjing 210093, China

[3] Jiangsu Key Laboratory of Artificial Functional Materials & Department of Materials Science and Engineering, Nanjing University, Nanjing 210093, China

[4] Collaborative Innovation Center of Advanced Microstructures, Nanjing University, Nanjing 210093, China

#These authors contributed equally to this work.

Corresponding authors: Y. -Y. Lv (lvyangws0801@nju.edu.cn), F. Tang (fengtang@nju.edu.cn).

# ABSTRACT

Recently, magnets with kagome lattice have garnered significant attention due to intriguing magnetic and electronic properties, and potential device applications. Here, we report crystal growth and transport properties of $Fe_2Ge$ crystals, in which Fe atoms form a quasi-kagome lattice within the *ab*-plane. Remarkably, $Fe_2Ge$ simultaneously exhibits giant anomalous Hall effect (AHE) and topological Hall effect (THE) over a wide temperature range up to above room temperature. The anomalous Hall conductivity reaches 501.56 $\Omega^{-1} \cdot cm^{-1}$ at 320 K, which exceeds that of most kagome magnetic materials above room-temperature. Additionally, the topological Hall resistivity in $Fe_2Ge$ gradually increases with rising temperature, reaching 0.34 $\mu\Omega$ cm ($-0.7$ T) at 320 K. Scaling analyses combined with first-principles calculations reveal that the giant AHE is predominantly contributed by the intrinsic Berry curvature associated with nodal-line features in momentum space within canted ferromagnetic state. Anisotropic magneto-transport, magnetic measurements and structural analysis suggest that the THE arises from the field-induced noncoplanar spin texture with nonzero scalar spin chirality in real space. These findings highlight a promising platform for elucidating the synergistic effects of Berry phases in both momentum and real spaces, and further provide clue to develop novel material candidates for topological spintronic devices working at room temperatures.

# I. INTRODUCTION

Kagome lattices, composed of corner-sharing triangles, are a prototypical setting for geometric frustration [1-3]. Their electronic structure can host Dirac fermions, flat bands, and van Hove singularities even in the absence of spin–orbit coupling (SOC) [4,5], making them an attractive platform for correlated, topological, and magnetic quantum phenomena [1,6-8]. A broad range of kagome materials has therefore been intensively studied, including the ferromagnets (FMs) $Co_3Sn_2S_2$ [9,10], $Fe_3Sn_2$ [11,12], and $Fe_5Sn_3$ [13,14]; the non-collinear antiferromagnets (AFMs) $Mn_3Sn$ [15,16], $Mn_3Ge$ [16,17], and $Mn_3Ga$ [18,19] and the superconducting kagome metals $AV_3Sb_5$(A = K, Cs, Rb) [20-22] etc. These systems exhibit a variety of remarkable properties, including superconductivity [23], topological Hall effect (THE) [24-26], anomalous Hall effect (AHE) [9,10,25,26] and skyrmion magnetic [27,28] etc, highlighting the importance of kagome materials for both fundamental research and potential applications in spintronics and quantum technologies [5].

$Fe_2Ge$ crystallizes in the hexagonal $P6_3/mmc$ space group (No.194) with lattice parameters $a = b = 4.056$ Å, $c = 5.040$ Å, $\alpha = 90.0°$, $\beta = 90.0°$ and $\gamma = 120°$ [29]. As shown in Figure 1(a), the crystal structure of $Fe_2Ge$ is a three-dimensional (3D) network that is constituted of the alternating connection of Fe-Ge polyhedrons stacking along the three directions. When projected onto the *ab*-plane, this framework reveals kagome-like nets formed by Fe and Ge atoms: the magnetic Fe atoms define the kagome plane, while a nonmagnetic Ge atom occupies the center of each hexagon. $Fe_2Ge$ can therefore be regarded as a quasi-kagome system. In fact, the crystal structure and magnetism of bulk $Fe_2Ge$ ingots were investigated extensively in the 1960s [29,30]. Subsequently, some experimental studies concerning the thin film properties of this material, focused mainly on the structure, magnetic and magnetotransport properties of non-stoichiometric $Fe_{1.7}Ge$ in thin film form grown on Ge(111) and iron-rich $Fe_2Ge$ thin films on silicon (100) substrates [31-34]. These studies prove that $Fe_2Ge$ exhibits the possible applications in spintronics. Additionally, Liu et al shows that $Fe_2Ge$ monolayer has a ferromagnetic (FM) with a buckled geometry and exhibits the massive Weyl points based on first-principles density-functional theory calculations [35]. The resulting broken mirror symmetry in the $Fe_2Ge$ monolayer induces a transformation from the Weyl nodal lines to Weyl points. The topological states of the $Fe_2Ge$ monolayers may be associated with large AHE, and be very promising for the utilization of future topological spintronics applications. However, to the best of our knowledge, the electrical or magneto-transport properties of bulk $Fe_2Ge$ single crystals with a quasi-kagome lattice have not yet been studied, despite their importance for comprehending its intrinsic quantum states and physical properties.

Here, we report the growth of high-quality $Fe_2Ge$ single crystals by the chemical vapor transport method and a systematic investigation of their anisotropic electronic and magnetic properties through both experimental measurements and first-principles calculations. It is shown that $Fe_2Ge$ exhibits both anisotropic giant AHE and THE above room temperature. The AHE is dominated by the intrinsic mechanism arising from the large Berry curvature of topological energy structure in momentum space, and the topological Hall effect is likely associated with a field-induced noncoplanar spin texture in real space. These findings highlight the cooperative roles of the quasi-kagome lattice magnetic structure and topological electronic structure in transport properties of $Fe_2Ge$.

## II. EXPERIMENTAL AND METHOD DETAILS

$Fe_2Ge$ single crystals were grown by the chemical vapor transport (CVT) method using $I_2$ as a transport agent. Initially, $Fe_2Ge$ polycrystalline powders were synthesized through a direct stoichiometric solid-state reaction of Fe (Aladdin, 99.95%) and Ge (Alfa Aesar, 99.99%) powders in an evacuated fused-silica tube (P~$4×10^{-6}$ Torr) at about 850 $^{o}C$ for several days. Subsequently, an appropriate amount of the as-prepared $Fe_2Ge$ polycrystalline powder was thoroughly mixed with purity iodine ($I_2$, Alfa Aesar, 99.999%) at a loading of about 5 mg/mL, and the mixture was then loaded into another evacuated and sealed quartz tube. This tube was then placed in a two-zone furnace to grow the crystals. The millimeter-sized crystals with metallic-luster (see the inset of Figure 1(b)) were obtained successfully after growing in a temperature profile of 800-900 $^{o}$C for over 20 days.

To facilitate the subsequent anisotropic property measurements, large crystals with intact surfaces were selected and precisely cut along specific crystallographic orientations using a diamond-wire saw. As a result, two oriented $Fe_2Ge$ crystal samples with mutually perpendicular crystal planes, namely the (*00l*) and (*hk0*) planes, were obtained, as illustrated in the inset of Figure 1(b). During the cutting process, it was essential to maintain a strict geometric perpendicularity between the diamond wire and the natural cleavage plane of the crystal, so as to minimize orientation deviations introduced by cutting and ensure the reliability of subsequent in-plane and out-of-plane measurements.

The crystallographic orientations and crystalline quality of the as-grown crystals were characterized using X-ray diffraction (XRD) (Ultima III Rigaku X-ray diffractometer, equipped with Cu $K_a$ radiation). The XRD measurements were collected over a $2\theta$ range of 10° to 90° at a scanning rate of 5° per minute. The element compositions of the $Fe_2Ge$ samples was determined by an energy-dispersive spectroscopy (EDS) spectrometer equipped in a scanning electron microscope (SEM) (FEI Quanta). The microstructure of the samples was characterized by a transmission electron microscope (TEM, Tecnai-F20, FEI, Inc.) operated at 200 kV.

The temperature-dependent resistivity and Hall resistivity were measured using a standard four-probe method in a 9 T Physical Property Measurement System (PPMS, Quantum Design, Inc.). The DC magnetization was measured using a Quantum Design Magnetic Property Measurement System (MPMS3-SQUID).

Our first-principles investigation of $Fe_2Ge$'s electronic structure was conducted using the Vienna *ab initio* Simulation Package (VASP) [36,37]. Exchange-correlation effects were treated with the Perdew-Burke-Ernzerhof (PBE) generalized gradient approximation [38,39]. A plane-wave basis set with a 400 eV energy cutoff was implemented. For electronic ground-state convergence, Γ-centered Monkhorst-Pack *k*-point meshes were generated via VASPKIT [40], maintaining a Brillouin zone sampling resolution of 0.03 $\frac{2\pi}{\text{Å}}$ throughout self-consistent field calculations. Self-consistent field iterations employed a stringent convergence threshold of $10^{-8}$ eV. All simulations incorporated spin-orbit coupling effects, with topological properties computed across all cases using the ToMSGKpoint package [41]. For the computation of Berry curvatures and anomalous Hall conductivity, we derived a tight-binding Hamiltonian via the Wannier90 package [42]. This Hamiltonian utilized maximally localized Wannier functions constructed from Fe $3d$ and Ge $3p$ orbitals as its basis. The anomalous Hall conductivity is evaluated by integrating the Berry curvature across all occupied bands,

$$\sigma_{\alpha\beta} = -\epsilon_{\alpha\beta\gamma} \frac{\mathrm{e}^2}{\hbar} \int_{\mathrm{BZ}} \frac{\mathrm{dk}}{(2\pi)^3} \sum_{\mathrm{n}} \mathrm{f_n(k)} \Omega_{\mathrm{n}}^{\gamma}(\mathrm{k})$$

Here, $f_n(\mathrm{k})$ denotes the Fermi-Dirac distribution function, $n$ represents the band index of occupied states, $\mathrm{k}$ is the wave vector, and $\Omega_n^{\gamma}(\mathrm{k})$ corresponds to the $\gamma$-th component of the Berry curvature. The Berry curvature itself derives from the Kubo-formula approach,

$$\Omega_{\mathrm{n}}^{\gamma}(\mathrm{k}) = -2\mathrm{Im} \sum_{\mathrm{m} \neq \mathrm{n}} \frac{\langle \Psi_n(\mathrm{k}) | v_\alpha | \Psi_m(\mathrm{k}) \rangle \langle \Psi_m(\mathrm{k}) | v_\beta | \Psi_n(\mathrm{k}) \rangle}{\left( \mathrm{E_m(k)} - \mathrm{E_n(k)} \right)^2}$$

Where $v_{\alpha(\beta)}$ is the velocity operator. Within the tight-binding framework, we employed the WannierTools package [43] to compute: (a) intrinsic AHC with a $201 \times 201 \times 201$ $k$-mesh, and (b) Berry curvatures across the $k_x$-$k_z$ plane with a $200 \times 200$ $k$-grid.

Using the ToMSGKpoint package, we found that the topological class at $U = 1$ eV and a canting angle of 25° in the maintext is case IIv [44]. Since inversion symmetry is still preserved, we further calculated the inversion-related topological invariant $\mathbb{Z}_4$, which applies to systems with inversion symmetry but without time-reversal symmetry. It is defined as $\mathbb{Z}_4 = \sum_{\alpha=1}^{8} \sum_{n=1}^{n_{occ}} \frac{1+\xi_n(k_\alpha)}{2}$, where $k_\alpha$ denotes the eight inversion-invariant momenta, $n$ labels the bands, $n_{occ}$ is the total number of occupied valence bands, and $\xi_n(k_\alpha) = +1$ or $-1$ is the parity eigenvalue of the $n$-th band. This invariant counts the total number of occupied bands with positive parity at the eight inversion-invariant momenta. A value of $\mathbb{Z}_4 = 1$ or 3 corresponds to a Weyl semimetal, whereas $\mathbb{Z}_4 = 2$ corresponds to an axion insulator. We obtained $\mathbb{Z}_4 = 3$, indicating that $Fe_2Ge$ is a Weyl semimetal, with Weyl points located at generic momentum points. By fitting the corresponding tight-binding model, we identified a pair of inversion-related Weyl points: P1 = (0.38133, 0.58292, 0.33480) $Å^{-1}$ with charge +1, and P2 = (−0.38133, −0.58292, −0.33480) $Å^{-1}$ with charge −1.

## III. RESULTS AND DISCUSSION

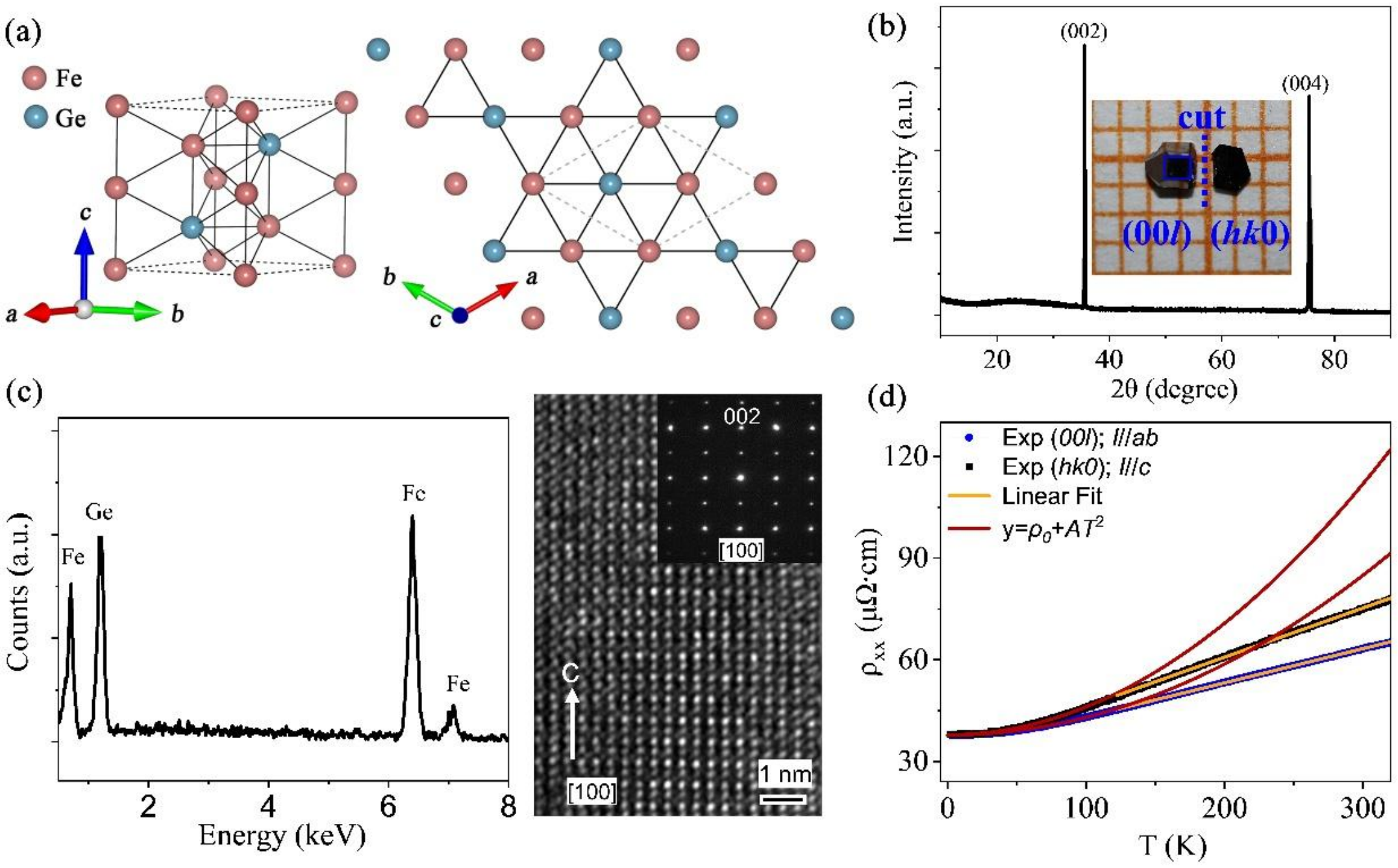

FIG. 1. Structure, composition, and temperature-dependent resistivity of $Fe_2Ge$ crystals. (a) Crystal structure of $Fe_2Ge$. (b) XRD pattern of $Fe_2Ge$ crystals; the inset shows a photograph of a representative crystal. (c) EDS spectrum (left) and high-resolution transmission electron microscopy (HRTEM) image (right) of $Fe_2Ge$. The inset shows the corresponding selected-area electron diffraction (SAED) pattern. (d) The temperature-dependent resistivity $\rho_{xx}$ of $Fe_2Ge$ measured from 2 to 320 K. The blue and black curves correspond to the configurations of *I*//*ab*-plane and *I*//*c*-axis, respectively. The red solid curve represents the fit using the Landau Fermi-liquid formula, $\rho_{xx} = \rho_0 + AT^2$ where $\rho_0$ is the residual resistivity and *A* is constant, while the yellow solid curve is the linear fit.

The XRD pattern of a representative $Fe_2Ge$ single crystal is depicted in Figure 1(b).

All diffraction peaks can be indexed to the (00*L*)-reflections, indicating that the maximum exposed surface is parallel to the *ab*-plane and that the *c*-axis is perpendicular to the surface. The left side of Figure 1(c) displays the energy dispersive spectroscopy (EDS) results of Fe and Ge elements in as-grown $Fe_2Ge$ crystals. Quantitative analysis yields an atomic ratio of Fe:Ge = 1.97:1.03, which is close to the stoichiometric composition. The high-resolution transmission electron microscopy (HRTEM) image and the corresponding selected area electron diffraction pattern on the right side of Figure 1(c) further confirm the high crystalline quality of the as-grown $Fe_2Ge$ crystals at the atomic scale. Figure 1(d) presents the temperature-dependent resistivity $\rho_{xx}$ of $Fe_2Ge$ crystals under zero magnetic fields. One can see, $Fe_2Ge$ exhibits the metallic behavior over the entire measured temperature range from 2 to 320 K. Quantitatively, $\rho_{xx}$ is 37.94 $\mu\Omega \cdot$cm at 320 K and 37.84 $\mu\Omega \cdot$cm at 2 K, respectively. In addition, the low-temperature resistivity below 125 K can be well fitted by $\rho_{xx} = \rho_0 + AT^2$ (see Figure 1(d)). This result suggests that electrons in $Fe_2Ge$ at low temperature can be well described by Landau Fermi liquid theory, indicating a sole electron-electron scattering mechanism in the electrical transport. Above 125 K, the temperature-dependent $\rho_{xx}$ of $Fe_2Ge$ exhibits an approximately linear temperature dependence, indicating that electron-phonon scattering becomes dominant in this regime. A similar temperature dependence of $\rho_{xx}$ has also been reported in several semimetallic systems, such as $WTe_2$ [45] and $TaAs_2$ [46].

As shown in Figure S1 in the Supplemental Material (SM), the temperature-dependent magnetic susceptibility measurements of $Fe_2Ge$ crystals indicate that $Fe_2Ge$ exhibits high-temperature ferromagnetism and the Curie temperature $T_c$ exceeds 320 K. The isothermal magnetization curves $M(H)$ measured at different temperatures are shown in Figure 2(a). The curves exhibit small magnetic hysteresis loops, and the field required to reach saturation gradually decreases with increasing temperature. At 2 K and 320 K, the saturation magnetization reaches approximately 1.77 and 1.55 $\mu_B/f.u.$, respectively. Motivated by the high-temperature ferromagnetic order of $Fe_2Ge$, we further systematically investigated the magneto-transport properties of $Fe_2Ge$ crystals.

The magnetic-field-dependent Hall resistivity $\rho_{xy}$ measured under *B//c*-axis and *I//ab*-plane from 2 K to 320 K is shown in Figure 2(b). Over the entire measured temperature range, $\rho_{xy}(B)$ exhibits pronounced low-field nonlinearity, indicating a sizable non-ordinary Hall contribution. This indicates the presence of AHE in the $Fe_2Ge$ crystal samples. To extract the anomalous component, the ordinary Hall contribution was firstly extracted by linearly fitting the high-field region (4-9 T) yielding $\rho_{xy}^{A+T}$. A typical example of this extraction at 2 K is shown in Figure 2(c), and the corresponding results at different temperatures are summarized in Figure 2(d). According to the *M*(*H*) curves measured at different temperatures, the anomalous Hall resistivity $\rho_{xy}^{A}$ can be estimated. As shown in Figure 2(e), obviously, $\rho_{xy}^{A}$ gradually increases with increasing temperature.

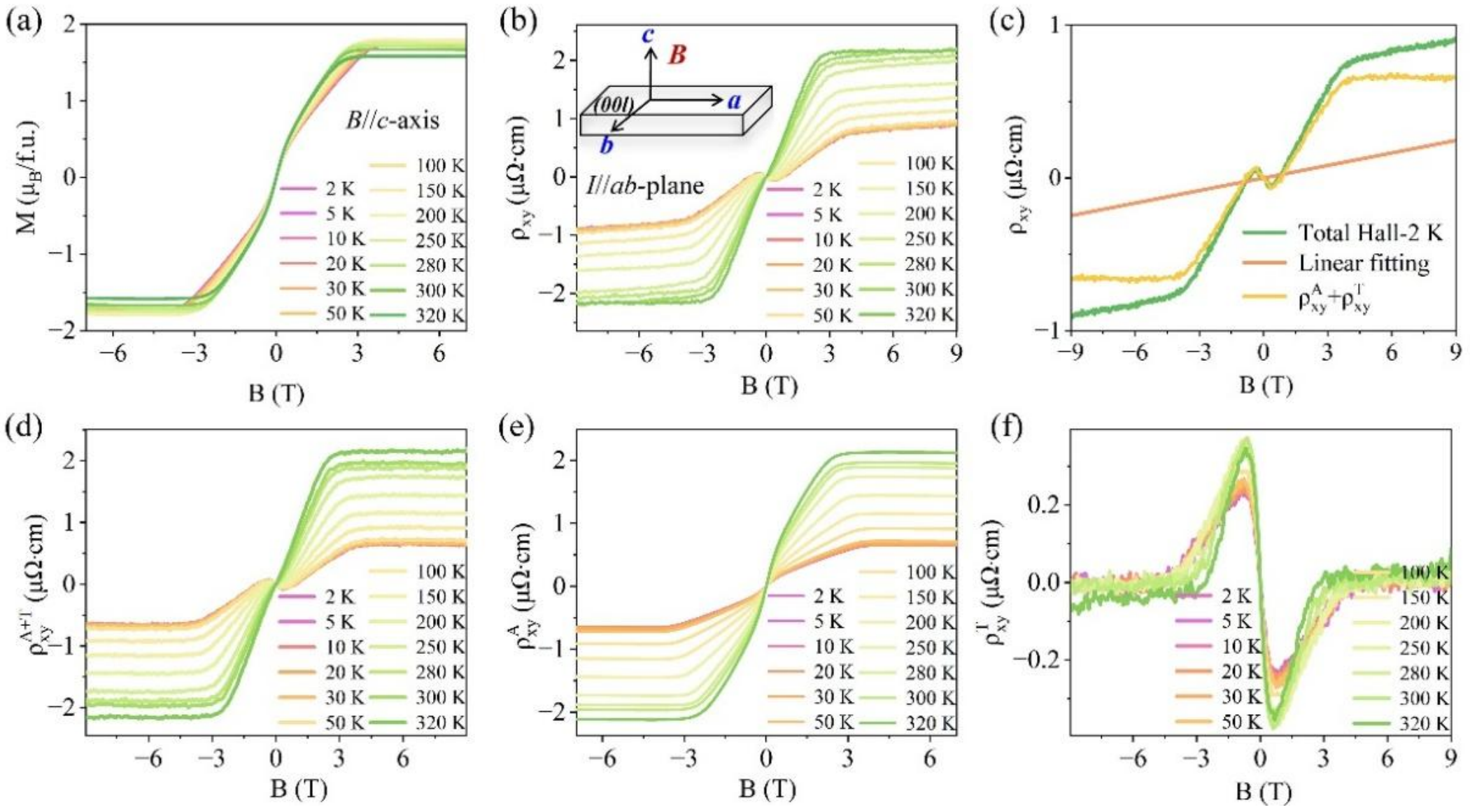

FIG. 2. Anomalous Hall effect and topological Hall effect of $Fe_2Ge$ crystals measured under *B//c*-axis and *I//ab*-plane. (a) Isothermal magnetization curves *M*(*H*) measured at different temperatures for *B//c*-axis. (b) Magnetic-field dependence of the total Hall resistivity $\rho_{xy}$ at different temperatures, inset: measurement configuration. (c) Decomposition of the Hall resistivity at 2 K. The green curve represents the total Hall resistivity $\rho_{xy}$, the orange line is the linear high-field fit, and the yellow curve corresponds to the sum of topological Hall resistivity and anomalous Hall resistivity $\rho_{xy}^{A+T}$. (d) Field dependence of $\rho_{xy}^{A+T}$ at different temperatures. (e) The anomalous

Hall resistivity $\rho_{xy}^{A}$ at different temperatures. (f) The topological Hall resistivity $\rho_{xy}^{T}$ at different temperatures.

In addition, we discovered an extra Hall resistivity that remained even after accounting for the contributions from both the ordinary-Hall-effect and AHE. This additional component may be attributed to THE. After further subtracting the anomalous Hall contribution from $\rho_{xy}^{A+T}$, the topological Hall resistivity $\rho_{xy}^{T}$ was obtained, as shown in Figure 2(f). The detailed extraction procedure is provided in Figure S2. Notably, $\rho_{xy}^{T}$ exhibits a clear peak-dip structure in the low-field region, with a characteristic field around 0.7 T, and then rapidly decreases with increasing field, ultimately disappearing at $B \sim 3.5$ T. It is worth noting that the topological-Hall-resistivity remains observable at 320 K, indicating that both the AHE and THE in $Fe_2Ge$ persist above room temperature.

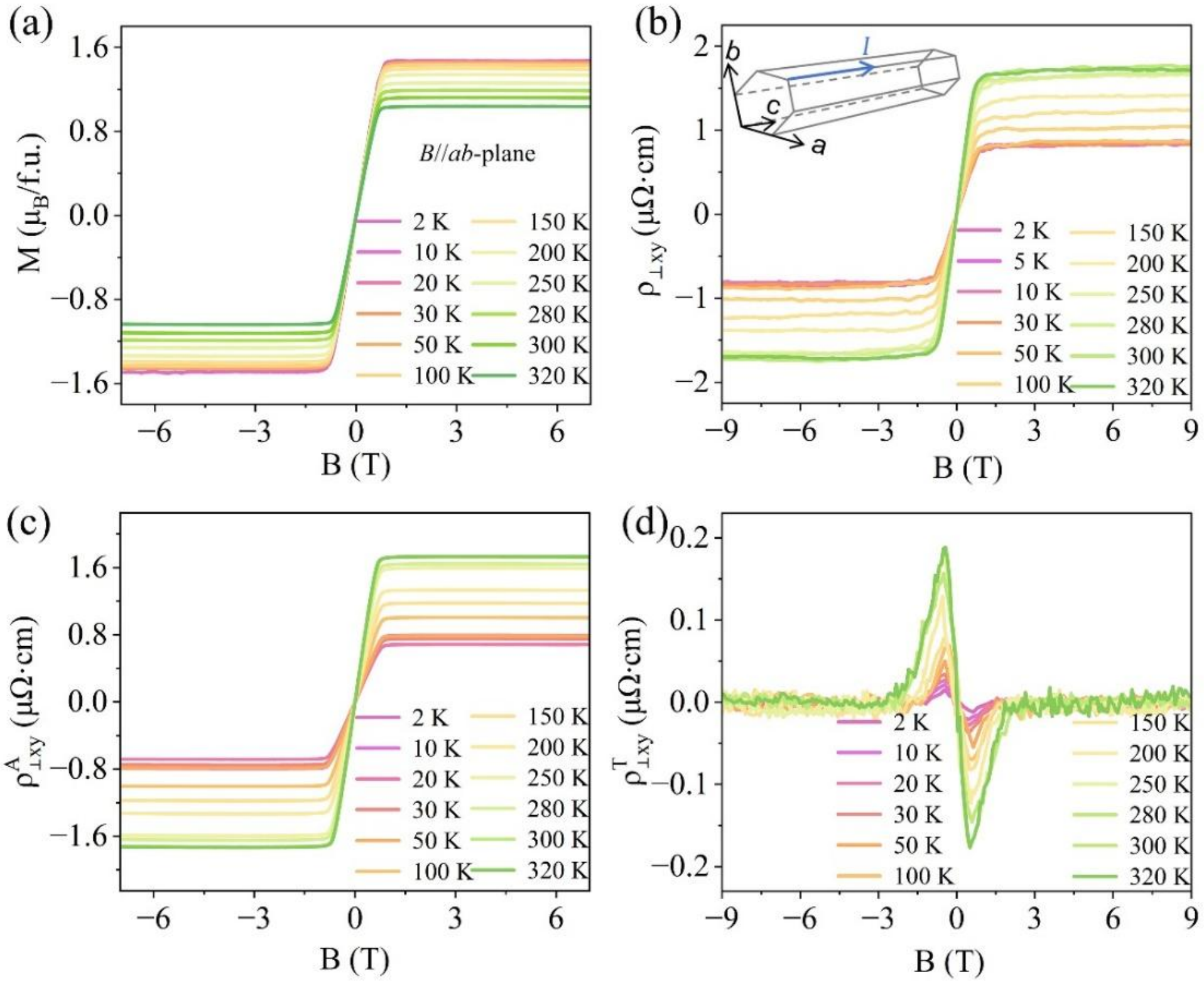

FIG. 3. Anomalous Hall effect and topological Hall effect of $Fe_2Ge$ crystals measured under *B//ab*-plane and *I//c*-axis. (a) Isothermal magnetization curves *M(H)* measured at different temperatures. (b) Magnetic-field dependence of the total Hall resistivity $\rho_{\perp xy}$ at different temperatures. Inset: measurement configuration. (c) The anomalous

Hall resistivity $\rho_{\perp xy}^{A}$ at different temperatures. (d) The topological Hall resistivity $\rho_{\perp xy}^{T}$ at different temperatures.

To further investigate the anisotropic response of $Fe_2Ge$, magnetization and Hall effect measurements were also performed in another configuration with *B//ab*-plane and *I//c*-axis. As illustrated in Figure 3(a), the *M(H)* curves reach saturate rapidly at relatively low fields, indicating that the magnetic moments are more easily aligned when the magnetic field is applied in the plane. The corresponding total Hall resistivity $\rho_{\perp xy}$ shown in Figure 3(b), also exhibits a pronounced anomalous Hall response whose magnitude increases with increasing temperature, consistent with the trend observed in the previous configuration. Using the same analysis procedure as in the previous configuration, the anomalous Hall resistivity $\rho_{\perp xy}^{A}$ and topological Hall resistivity $\rho_{\perp xy}^{T}$ were extracted and are shown in Figures 3(c) and 3(d), respectively. Both contributions increase with increasing temperature and remain clearly discernible up to 320 K. Notably, compared with the configuration of *B//c*-axis and *I//ab*-plane, the anomalous Hall response in the present configuration tends to saturate at a much lower field of ~0.8 T, whereas the corresponding saturation field in the former case is about 3.5 T. This contrast is consistent with the magnetization behavior and reflects the pronounced easy-plane magnetic anisotropy of $Fe_2Ge$, similar to that reported in kagome systems such as $Fe_3Sn$ [47]. These results demonstrate that Hall effect in $Fe_2Ge$ is strongly anisotropic, characterized by orientation-dependent AHE and THE.

To further elucidate the physical origin of AHE in $Fe_2Ge$, we plot the temperature-dependent saturated magnetic moments and the anomalous Hall conductivity (AHC) of $Fe_2Ge$ crystals under the two measurement configurations. Obviously, the saturated magnetization and AHC firstly increase and then decrease with increasing temperature. Notably, $Fe_2Ge$ maintains a large AHC over a wide temperature range extending above room temperature. For the configuration of *B//c*-axis and *I//ab*-plane, the AHC is approximately 456.46 $\Omega^{-1}\cdot cm^{-1}$ at 2 K, increases to 501.56 $\Omega^{-1}\cdot cm^{-1}$ at 320 K, and reaches a maximum value of ~511 $\Omega^{-1}\cdot cm^{-1}$ at 250 K. As shown in Figure 4(b), such large AHC values (501.56 $\Omega^{-1}\cdot cm^{-1}$) above room temperature are comparable to or larger than those of several representative kagome materials with AHE at room temperature [48-57].

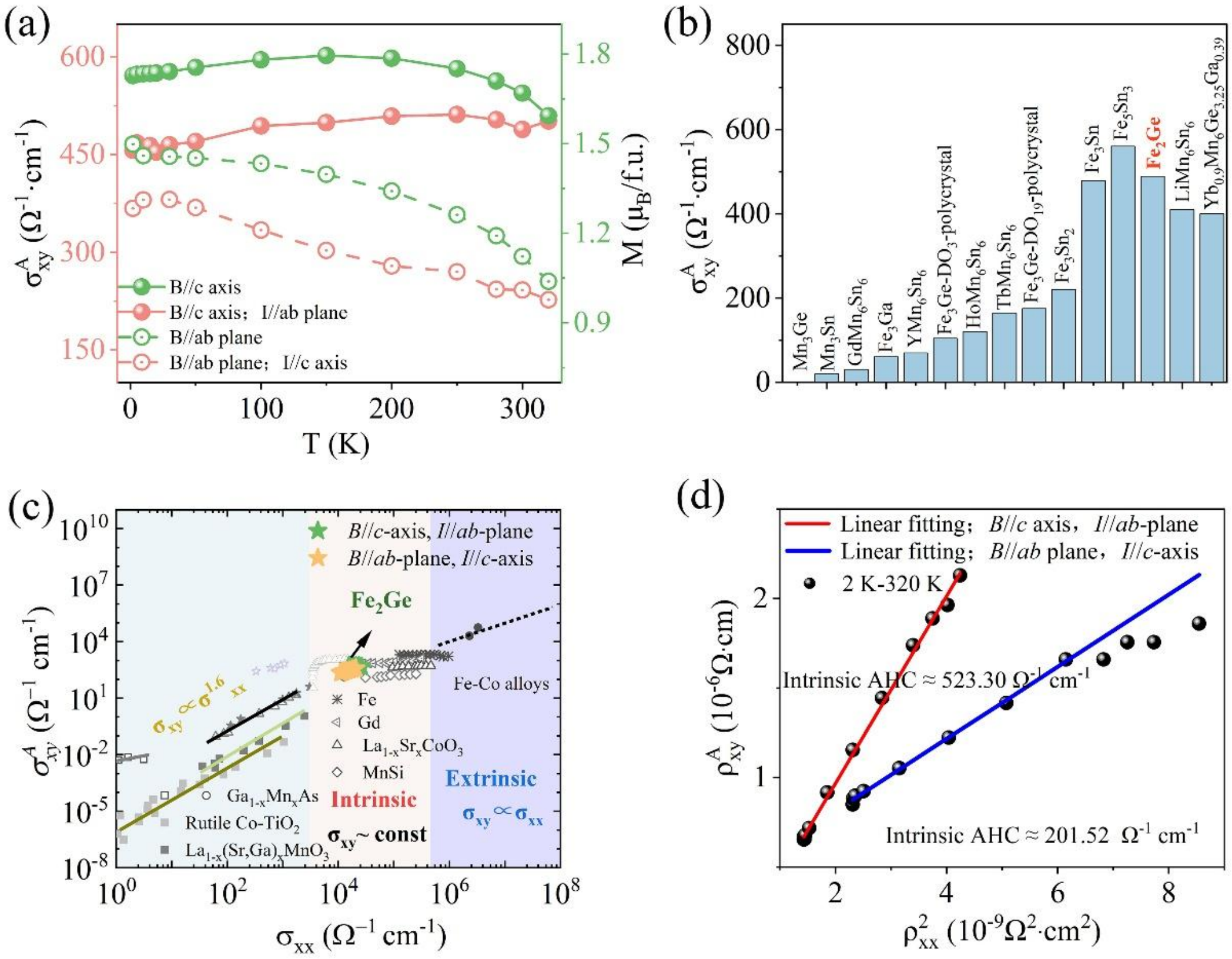

FIG. 4. Analysis of anomalous Hall effect in $Fe_2Ge$ crystals. (a) Temperature dependent anomalous Hall conductivity (AHC) $\sigma_{xy}^{A}$ (left axis) and the saturated magnetization $M_s$ (right axis). Red symbols represent $\sigma_{xy}^{A}$, while green symbols denote $M_s$. Solid symbols correspond to the *B*//*c*-axis, *I*//*ab*-plane configuration, and open symbols correspond to the *B*//*ab*-plane and *I*//*c*-axis configuration. (b) Comparison of AHC in $Fe_2Ge$ at room-temperature with those of other kagome materials [14,50-58]. (c) Full logarithmic plot of $\sigma_{xy}^{A}$ versus $\sigma_{xx}$ for various materials, spanning from the dirty regime to the extrinsic regime. $Fe_2Ge$ exhibits large AHC over a wide temperature range and falls in the intrinsic regime. The light-blue, light-pink, and light-purple regions denote the bad-metal regime, the intrinsic regime, and the high-purity regime dominated by skew scattering, respectively. (d) Scaling

plot of $\rho_{xy}^{A}$ versus $\rho_{xx}^{2}$. The red and blue solid lines are linear fits for the *B*//*c*-axis, *I*//*ab*-plane and *B*//*ab*-plane and *I*//*c*-axis configuration, respectively, and their slopes correspond to the intrinsic AHC.

Subsequently, we plotted $\sigma_{xy}^{A}$ versus $\sigma_{xx}$ on a unified logarithmic scaling diagram, as shown in Figure 4(c). According to the established scaling framework [59], in the super-clean regime with $\sigma_{xx} > 10^{6}\ \Omega^{-1}\cdot cm^{-1}$, $\sigma_{xy}^{A}$ scales linearly with $\sigma_{xx}$ due to skew scattering. In the moderately dirty regime with $10^{4}\ \Omega^{-1}\cdot cm^{-1} < \sigma_{xx} < 10^{6}\ \Omega^{-1}\cdot cm^{-1}$, $\sigma_{xy}^{A}$ is nearly independent of $\sigma_{xx}$, consistent with the intrinsic mechanism. As for the bad metal regime with $\sigma_{xx} < 10^{4}\ \Omega^{-1}\cdot cm^{-1}$, a universal scaling relation of $\sigma_{xy}^{A} \propto \sigma_{xx}^{1.6}$ is satisfied. The AHC of the $Fe_2Ge$ single crystals measured under both configurations at various temperatures fall in the intrinsic regime and exhibit only weak dependence on $\sigma_{xx}$, indicating that the giant AHE in $Fe_2Ge$ is predominantly originated from the intrinsic mechanism.

This interpretation is further supported by the scaling relation between $\rho_{xy}^{A}$ and $\rho_{xx}^{2}$. Following Ref. [60], the anomalous Hall resistivity can be analyzed using the following equation:

$$\rho_{xy}^{A}(T) = (\alpha\rho_{xx0} + \beta\rho_{xx0}^{2}) + \gamma\rho_{xx}^{2}(T) \tag{1}$$

where $\rho_{xx0}$ represents the residual longitudinal resistivity, and $\alpha$, $\beta$, $\gamma$ correspond to the contributions from skew scattering, side-jump and the intrinsic Berry curvature (BC), respectively [61-63]. As shown in Figure 4(d), $\rho_{xy}^{A}$ exhibits an approximately linear dependence on $\rho_{xx}^{2}$ over the temperature range from 2 K to 320 K for both configurations. The fitted slopes yield intrinsic AHC values of about 523.30 and 201.52 $\Omega^{-1}\cdot cm^{-1}$ for *B*//*c*-axis, *I*//*ab*-plane and *B*//*ab*-plane and *I*//*c*-axis, respectively. Although a few data points deviate slightly from the fitting lines, the overall linear trend remains clear, similar behavior has been observed in other compounds [10,64-66]. These results further support the conclusion that the AHE in $Fe_2Ge$ is intrinsic-dominated and exhibits pronounced anisotropy.

We also performed first-principles calculations of magnetic structure and electronic structure in $Fe_2Ge$ to further clarify the microscopic origin of the intrinsic AHE. The calculations show that the total energy is minimized when the magnetic moments lie within the $xy$ plane, in agreement with experiment, and reveal several symmetry-equivalent easy directions. We first selected the configuration with magnetic moments aligned along the $y$ axis (one of the easy directions) for subsequent analysis. In this configuration, which corresponds to magnetic space group 63.464 in the Belov-Neronova-Smirnova notation, nodal lines emerge in the $k_x$-$k_z$ plane. However, symmetry of this magnetic space group requires that the AHC $\sigma_{xy}^{A}$ vanishes (see the SM for details), in contrast to the experimentally observed finite AHC.

Then we tilted the magnetic moment away from the $y$ axis toward the $z$ axis within the $yz$ plane by an angle of 25°, a value consistent with the canting angle inferred from the experimental magnetic anisotropy ratio. The corresponding magnetic structure and band structure are displayed in Figures 5(a) and 5(b), respectively. Upon tilting, the magnetic space group is lowered to 12.62, consequently, the original nodal lines in the $k_x$-$k_z$ plane become gapped and $Fe_2Ge$ transforms from a nodal-line semimetal into a Weyl semimetal (as detailed in the Experimental and method section). Nevertheless, the symmetry constraints at this stage allow the existence of pronounced Berry curvature near the gapped nodal lines (see the SM for details), leading to nonvanishing $\sigma_{xy}^{A}$ (see the SM for details). Accordingly, integrating the Berry curvature over the occupied states yields an in-plane AHC of 228 $\Omega^{-1}\cdot cm^{-1}$, a magnitude close to the intrinsic AHC extracted from the experiment. The corresponding Berry curvature and AHC are shown in Figures 5(c) and 5(d). The calculated results under $U = 1$ eV with canting angles of 0°, 15°, and 35° are presented in SM. Comparative analysis suggests that $Fe_2Ge$ should be a canted ferromagnetic with a canting angle of 25° from the $y$ axis toward the $z$ axis within the $yz$ plane. Therefore, the giant AHC in $Fe_2Ge$ originates primarily from the Berry curvature accumulation around the gapped nodal lines, rather than from extrinsic scattering mechanisms.

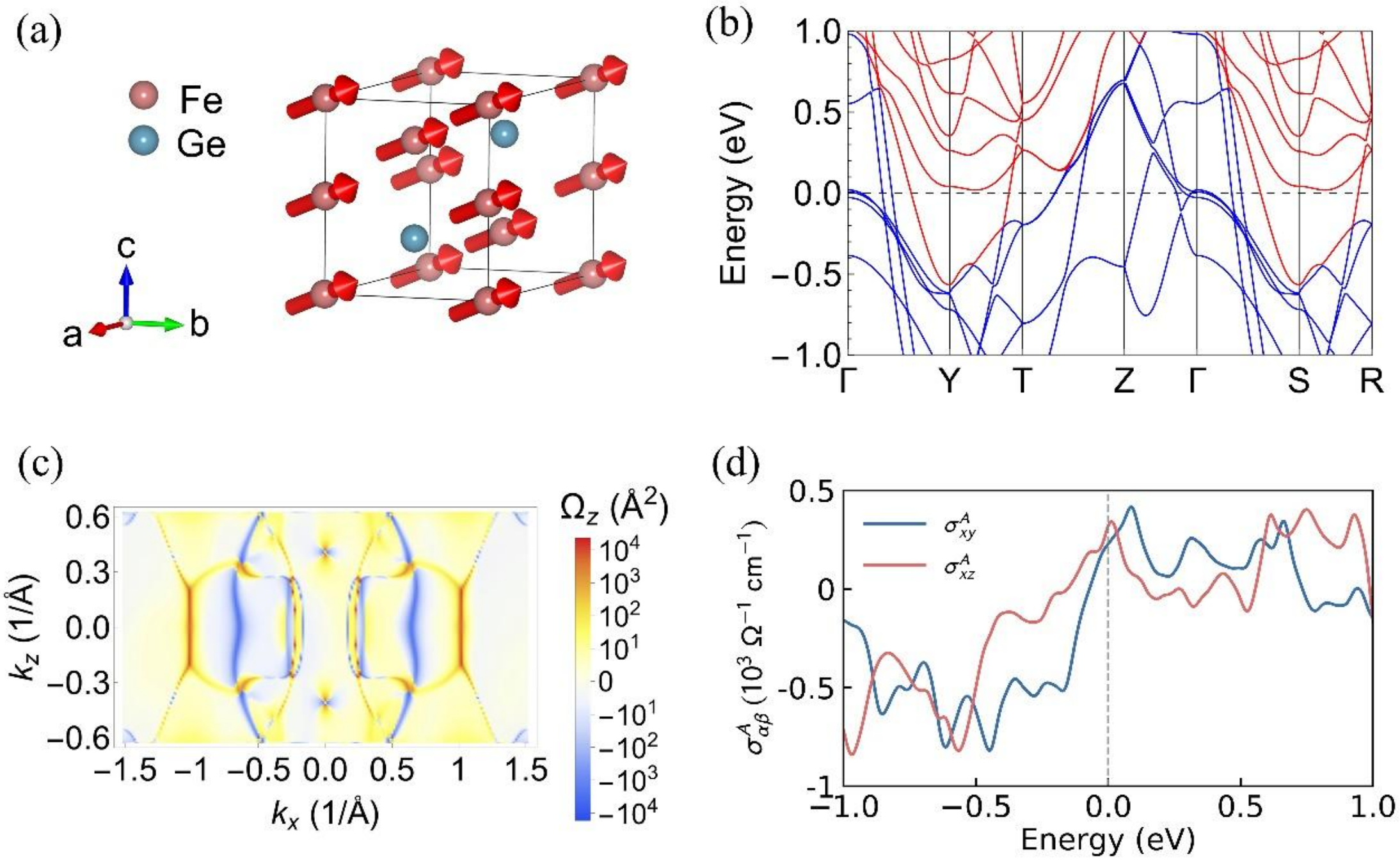

FIG. 5. First-principles calculations of $Fe_2Ge$. (a) Crystal structure of $Fe_2Ge$, with the magnetic moment canted 25° from the $y$-axis toward the $z$-axis in the $yz$ plane. (b) The band structure along the high-symmetry path with spin-orbit coupling (SOC) and Hubbard interaction of $U = 1$ eV applied to the Fe-$d$ electrons, the red and blue lines denote the bands whose indices are larger and smaller than electron filling $\nu$ (per unit cell), respectively. (c) The Berry curvature component $\Omega_z$ on the $k_x$-$k_z$ plane. (d) Energy-dependent anomalous Hall conductivity (AHC).

Having established the momentum-space Berry-curvature origin of the intrinsic AHE, we next turn to the THE in $Fe_2Ge$. To investigate the possible physical mechanism underlying the THE, isothermal magnetization $M(H)$ curves were measured for $Fe_2Ge$ crystals with the magnetic field applied along the $ab$-plane, and $c$-axis at 2 K and 300 K, respectively, as shown in Figures 6(a) and 6(b). When the magnetic field is applied along the $c$-axis, the $M(H)$ curves exhibit a weak kink at approximately $B \approx 0.7$ T and a clear slope change near $B \approx 3.5$ T, in good correspondence with the emergence and disappearance of the topological Hall signal, suggesting that the system likely undergoes a spin-reorientation (SR) transition under the applied magnetic field. This interpretation is further supported by first-principles calculations, which reveal that the magnetic ground state of $Fe_2Ge$ prefers a ferromagnetic state with a slight canting toward the *c*-axis, thereby providing a natural basis for field-induced spin reorientation.

Based on the above analysis of anisotropic magnetization, first-principles calculations, crystal geometric characteristics, and the contour plot of the topological Hall resistivity measured under *B*//*c*-axis and *I*//*ab*-plane, we construct the temperature-field magnetic phase diagram of $Fe_2Ge$, as shown in Figure 6(c). First-principles calculations indicate that, in the zero-field ground state, $Fe_2Ge$ tends to adopt a collinear ferromagnetic structure with spins slightly canted with respect to the *ab*-plane. In such a state, the scalar spin chirality is zero and therefore cannot directly give rise to THE. However, the characteristic quasi-kagome three-dimensional frustrated network of $Fe_2Ge$ may provide a structural basis for the formation of field-induced noncoplanar spin textures. As shown in Figure 6(d), in the crystal structure of $Fe_2Ge$, the Fe-I and Fe-II atoms are bridged by Ge atoms, forming Fe-I–Ge–Fe-II exchange paths. Along this pathway, the inequivalent Fe-Ge bond lengths break the local inversion symmetry. According to the Dzyaloshinskii-Moriya theory [67] and Moriya’s symmetry rules [68], when the bond center between two magnetic ions lacks an inversion center, a finite Dzyaloshinskii-Moriya interaction (DMI) is allowed along this exchange path in the presence of spin-orbit coupling. The DMI tends to induce a relative canting between neighboring Fe spins, whereas the Heisenberg symmetric exchange, magnetocrystalline anisotropy, and external magnetic field tend to stabilize a specific magnetic order, lock the easy magnetization direction, and drive the spins to rotate toward the field direction, respectively [67,69]. Therefore, these competing energy terms may collectively regulate the canting and rearrangement of local spins in $Fe_2Ge$, providing a possible mechanism for the formation of noncoplanar spin textures in the intermediate-field region. In addition, the earlier neutron diffraction study on $Fe_{1.77}Ge$ specimens reported a canted magnetic structure in the basal plane, further verifying that our above deductions are physically reasonable [29].

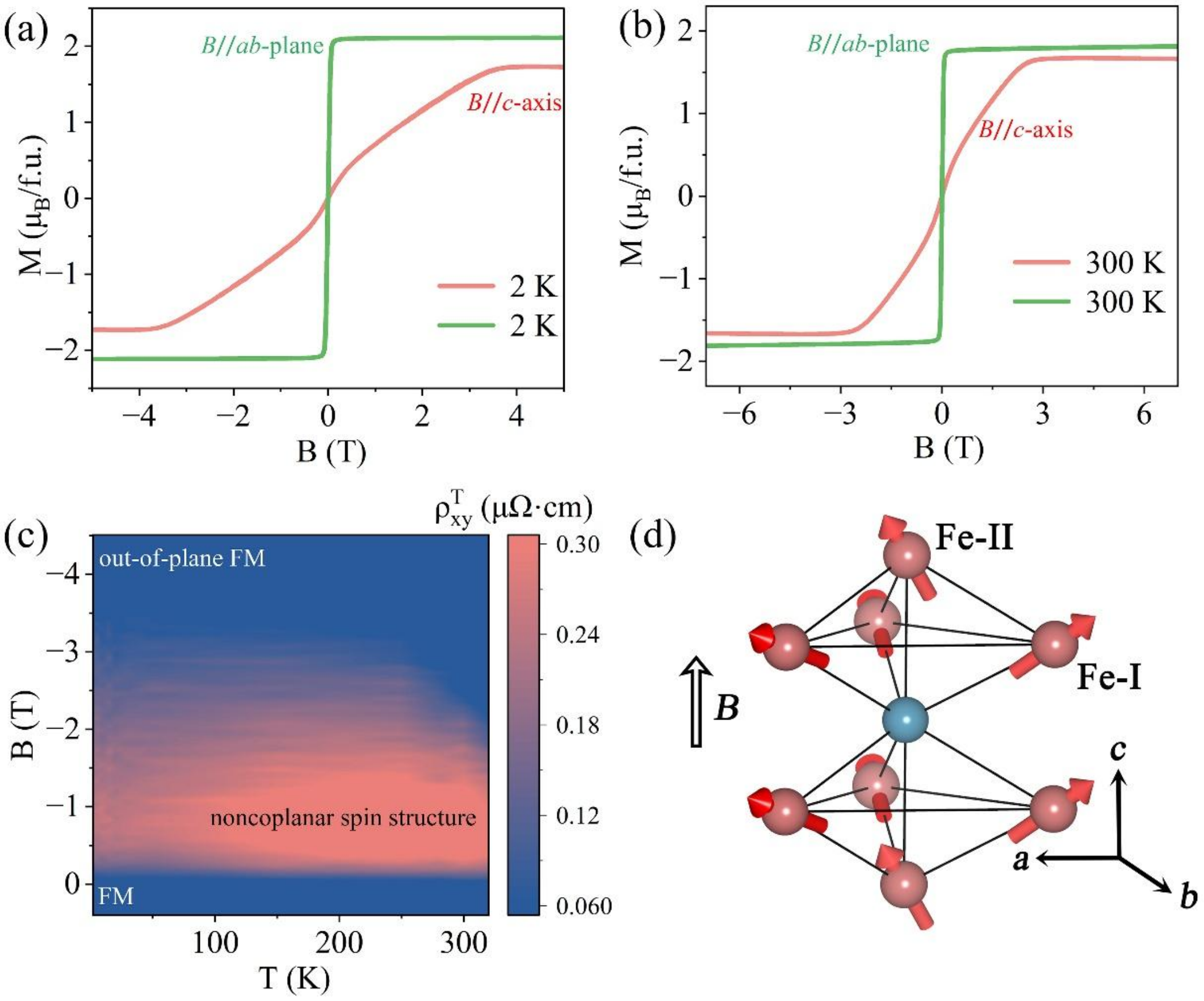

FIG. 6. Magnetic anisotropy and temperature-field magnetic phase diagram of $Fe_2Ge$ crystals. (a, b) Magnetization as a function of the magnetic field along the *ab*-plane and along the *c*-axis for $Fe_2Ge$ measured at (a) 2 K and (b) 300 K. (c) Inferred temperature-field magnetic phase diagram of $Fe_2Ge$ based on the contour plot of the topological Hall resistivity for *B*//*c*-axis and *I*//*ab*-plane. The pink region in the middle indicates a possible noncoplanar spin structure. (d) Schematic illustration of a possible noncoplanar spin arrangement between the Fe-I and Fe-II sites.

Upon application of an external magnetic field, the local spin network, initially in a canted collinear state, undergoes a Zeeman-energy-driven spin reorientation. Owing to the constraint imposed by magnetic frustration, spins at different lattice sites cannot maintain a rigid synchronous rotation during their reorientation toward the field direction. This asynchronous spin rotation likely promotes the formation of a long-range or local noncoplanar spin texture in the intermediate-field region (approximately 0.7-3.5 T), such as an umbrella-like or tilted conical magnetic structure. The field-induced noncoplanar intermediate state can endow conduction electrons with a nonzero real-space Berry phase, thereby leading to the macroscopic topological Hall signal. As shown in Figures 2(f) and 3(d), the sharp rise in the topological Hall signal coincides well with the initial switching field of the $M(H)$ curve near 0.7 T. When the applied magnetic field exceeds 3.5 T, the spins become fully polarized into an out-of-plane collinear alignment parallel to the external field, the noncoplanar magnetic structure is destroyed, the scalar spin chirality returns to zero, and the topological Hall signal rapidly weakens and eventually disappears. Overall, as the magnetic field increases, $Fe_2Ge$ evolves continuously from a low-field tilted-spin state to a high-field out-of-plane ferromagnetic state, while the formation and evolution of an intermediate noncoplanar spin structure yield a nonzero real-space Berry phase for conduction electrons and give rise to THE.

# IV. CONCLUSION

In this work, high-quality single crystals of the quasi-kagome compound $Fe_2Ge$ were successfully synthesized via the chemical vapor transport method, and their anisotropic transport properties were systematically investigated. Experimentally, the anomalous Hall effect (AHE) was observed up to and above room temperature for both magnetic-field orientations, namely with the field applied perpendicular and parallel to the *c*-axis. Meanwhile, a topological Hall effect (THE) was also identified over the same temperature range. Quantitatively, the anomalous Hall conductivity (AHC) under *B*//*c*-axis and *I*//*ab*-plane reaches 501.56 $\Omega^{-1}\cdot cm^{-1}$ at 320 K, while the topological Hall resistivity reaches 0.34 $\mu\Omega$ cm (-0.7 T) at 320 K, exceeding those reported for most kagome topological materials above room temperature. Scaling-law analysis combined with first-principles calculations indicates that the AHE in $Fe_2Ge$ mainly originates from the large Berry curvature associated with nodal-line features in momentum space within the canted ferromagnetic state. Anisotropic magneto-transport and magnetic measurements suggest that $Fe_2Ge$ may exhibit canting ferromagnetism and the THE is likely linked to a field-induced noncoplanar spin texture carrying nonzero scalar spin chirality in real space. These findings not only deepen the understanding of magneto-transport in kagome magnetic topological materials, but also establish the promising material candidate for room-temperature spintronic applications.

## ACKNOWLEDGMENTS

This work was supported by the National Natural Science Foundation of China (Grant No. 52331008, 12474044, 12322404, 92463304, 52272002, and 52572008), the Natural Science Foundation of Jiangsu Province (Grant No. BK20253012, No. BK20242013 and BK20241805), and the National Key RD Program of China (Grant No. 2023YFA1406903).

## DATA AVAILABILITY

The data that support the findings of this study are available from the corresponding author upon reasonable request.

## CONFLICTS OF INTEREST

Authors declare no conflict of interest.